\documentclass[aps,prd,preprint,superscriptaddress,showkeys,nofootinbib,longbibliography]{revtex4-2}

\usepackage{amsmath,amssymb,amsfonts}
\usepackage{mathrsfs}
\usepackage{graphicx}
\usepackage{xcolor}
\usepackage{float}
\usepackage{bm}
\usepackage{booktabs}
\usepackage[colorlinks=true,allcolors=blue]{hyperref}

\usepackage{etoolbox}
\hypersetup{pdfauthor={Li-e Qiang and Peng Xu},pdftitle={Probing Cosmic Topology with the Stochastic Gravitational-Wave Background: Discrete Spectra, Cubic Selection Rules, and Pulsar-Timing-Array Projection}}
\makeatletter
\AtBeginDocument{%
  \renewcommand{\thesection}{\arabic{section}}%
  \renewcommand{\thesubsection}{\thesection.\arabic{subsection}}%
  \renewcommand{\thesubsubsection}{\thesubsection.\arabic{subsubsection}}%
  \def\p@subsection{}\def\p@subsubsection{}%
  \def\@seccntformat#1{\csname the#1\endcsname\quad}%
}
\patchcmd{\@affilcomma}{#1\@ifx}{\@alph{#1}\@ifx}{}{\GenericError{}{Affiliation list patch failed}{}{}}
\patchcmd{\@affil@script}{\def\@thefnmark{#1}}{\def\@thefnmark{\@alph{#1}}}{}{\GenericError{}{Affiliation marker patch failed}{}{}}
\def\frontmatter@thefootnote{\ifnum\c@mpfootnote=1 \ensuremath{\dagger}\else \ensuremath{*}\fi}
\def\frontmatter@title@above{\addvspace{18pt}}
\def\frontmatter@title@format{\centering\bfseries\fontsize{14.4}{20}\selectfont\parskip\z@skip}
\def\frontmatter@title@below{\addvspace{10pt}}
\def\frontmatter@above@affiliation@script{\centering\addvspace{12pt}\parskip7pt}
\def\active@comma{,}
\AtBeginDocument{\def\frontmatter@affiliationfont{\normalfont\small\itshape\baselineskip=15pt}}
\def\frontmatter@keys@format{\small\parindent\z@\parskip\z@\raggedright}
\def\@keys@name{\textbf{Keywords}\quad}
\def\frontmatter@RRAPformat#1{%
  \par\vspace{17pt}\minipagefootnote@here
  \vspace{14pt}\@keywords@produce\@keywords
  \vspace{12pt}\begingroup\small\centering #1\par\endgroup
  \let\@keywords\@empty
}
\makeatother
\begin{document}

\title{Probing Cosmic Topology with the Stochastic\\
Gravitational-Wave Background: Discrete Spectra,\\
Cubic Selection Rules, and Pulsar-Timing-Array Projection}

\author{Li-e Qiang}
\email[Li-e Qiang\quad]{qianglie@nssc.ac.cn}
\affiliation{National Space Science Center, Chinese Academy of Sciences, 1~Zhongguancun Nan'ertiao, Haidian District, Beijing 100190, China}

\author{Peng Xu}
\email[Corresponding author: Peng Xu\quad]{xupeng@imech.ac.cn}
\affiliation{Center for Gravitational Wave Experiment, National Microgravity Laboratory, Institute of Mechanics, Chinese Academy of Sciences, 15~Beisihuanxi Road, Beijing 100190, China}
\affiliation{Key Laboratory of Gravitational Wave Precision Measurement of Zhejiang Province, Hangzhou Institute for Advanced Study, University of Chinese Academy of Sciences, 1~Xiangshan Branch Road, Hangzhou 310024, China}
\affiliation{Taiji Laboratory for Gravitational Wave Universe (Beijing/Hangzhou), University of Chinese Academy of Sciences (UCAS), 19A~Yuquan Road, Beijing 100049, China}

\date[]{November 6, 2026}

\begin{abstract}
Compact spatial topology restricts tensor eigenmodes in a Friedmann-Lema\^itre-Robertson-Walker universe and can leave signatures in the stochastic gravitational-wave background (SGWB).  We develop a compact-space tensor-mode treatment for the cubic 3-torus $T^3$, with the 3-sphere $S^3$ as a maximally symmetric comparison.  Recovering the flat continuum limit for the polarization-summed dimensionless primordial tensor power requires each compact state to carry $2\pi^2/K^3$; for $S^3$, the transverse-traceless tensor-Laplacian eigenvalue $q_n^2=(n^2-3)/R^2$ differs from the dynamical wavenumber $K_n^2=(n^2-1)/R^2$ that determines the line frequency and transfer function.  A standard high-frequency transfer envelope gives an approximately constant flat reference in $\Omega_{\rm GW}(f)$ for radiation-entry modes.  For an equal-sided $T^3$, complete $O_h$ orbits with group-invariant mean weights yield an exact selection rule for the fixed-orientation, orbit-averaged intensity template: $\bar a_{\ell m}$, and hence $C_\ell^{\rm tpl}$, vanish for $\ell=1,2,3,5,7,9,\ldots$.  The centered ensemble covariance and realization-dependent angular power $\widehat C_\ell$ need not vanish at these multipoles.  Allowed template amplitudes depend on shell and frequency window, not symmetry alone.  We project the cubic template into pulsar-timing-array response space in the Earth-term approximation.  For $L=28\,{\rm Gpc}$ and the five lowest Fourier bins of a 16.03-yr data set, a finite-bin estimate gives $\epsilon_4\leq1.29\times10^{-8}$, while a conditional fixed-effective-noise forecast for the 67-pulsar NANOGrav configuration gives the mode-optimized envelope $\rho_4<4.40\times10^{-16}$ in the center-frequency Earth-term model.  The exact cubic mean-template rule thereby defines a low-dimensional topology channel, while the benchmark places its fiducial primordial amplitude far below present sensitivity.
\end{abstract}

\maketitle

\section{Introduction}

The global spatial topology of the Universe is a boundary condition on cosmology; it is not determined locally by the Einstein equations.  In a Friedmann-Lema\^itre-Robertson-Walker (FLRW) spacetime the local curvature fixes the universal covering space, but the spatial section may still be a compact quotient.  The 3-sphere $S^3$, the flat 3-torus $T^3$, and compact hyperbolic quotients are all admissible constant-curvature examples \cite{LachiezeRey1995,Levin2002}.

Most observational searches for topology have used the cosmic microwave background (CMB).  The circles-in-the-sky method searches for matched temperature patterns on the last-scattering surface (LSS), which occur when the topological scale is smaller than the diameter of the LSS \cite{Cornish1998}.  Planck temperature data place strong limits on small compact flat models \cite{Planck2015Topology}.  These searches, however, become geometrically insensitive when the fundamental domain exceeds the LSS diameter; then the LSS does not intersect itself, and matched circles disappear.  Other CMB signatures can remain, but they are weak and are limited by cosmic variance and foreground degeneracies.

The recent evidence for a nanohertz SGWB reported by NANOGrav, EPTA/InPTA, CPTA, and PPTA \cite{NANOGrav2023Evidence,EPTA2023GWB,CPTA2023,PPTA2023} motivates asking whether gravitational waves provide an independent topology probe.  Tensor perturbations propagate with negligible interaction after production, so their allowed eigenmodes are sensitive to global boundary conditions.  Space-based interferometers such as LISA \cite{LISA2017}, Taiji \cite{Taiji2021}, and TianQin \cite{TianQin2016} will extend stochastic-background measurements to higher frequencies.  The observable, however, is not a direct image of the full spatial manifold.  It is a locally measured stochastic radiation field filtered through detector response functions.

Previous work has reviewed cosmic topology as a probe of global spatial geometry \cite{Reboucas2005}, and exact vacuum solutions with compact $T^3$ or $S^3$ spatial topology have long served as laboratories for classical general relativity \cite{Gowdy1971,GriffithsPodolsky2009}.  Recent work on reflective cosmic boundaries and merger echoes \cite{Shi2025} is conceptually distinct from the periodic compactification considered here.  Systematic topology constraints remain dominated by CMB analyses, including recent Euclidean-manifold searches by the COMPACT Collaboration \cite{COMPACT2023}.  Here we formulate the corresponding compact-space tensor-mode problem for the SGWB.

We focus on two analytically tractable cases.  The equal-sided cubic torus $T^3$ is the simplest model with a nontrivial but highly constrained angular pattern.  Its discrete wave vectors form complete orbits of the full octahedral point group $O_h$, making the orbit-averaged selection rule sharp and analytically controllable.  Other compact flat quotients generally have different or lower point-group symmetries and orbit structures and therefore require topology-specific template calculations.  The 3-sphere $S^3$ has a known tensor spectrum and finite mode count, while maximal symmetry makes its ensemble-mean template rotationally invariant.  Compact hyperbolic manifolds also have discrete spectra, while noncompact finite-volume hyperbolic spaces may have continuous components associated with cusps; these cases require separate tensor-harmonic and quotient-group analyses.

An essential normalization point is that the compact mode sum must reproduce the standard flat continuum limit.  If $P_T(K)$ denotes the polarization-summed dimensionless primordial tensor power, the flat variance contains $d\ln K\,P_T(K)$, or equivalently $d^3K\,(2\pi^2/K^3)P_T(K)/(2\pi)^3$.  The same $2\pi^2/K^3$ factor must accompany the compact eigenmodes.  With this normalization and the usual high-frequency tensor transfer envelope, a scale-invariant primordial tensor spectrum gives an approximately flat $\Omega_{\rm GW}$ at frequencies corresponding to radiation-era horizon entry.  Relative to existing CMB-topology studies and generic PTA anisotropy formalisms, the additions developed here are the compact tensor-state normalization, including the distinction between $q_n$ and $K_n$ on $S^3$, and the expression of the cubic $O_h$ mean-template subspace directly in PTA response space.

The main topology-specific result is the cubic selection rule for $T^3$.  For complete $O_h$ orbits with equal ensemble-mean weights within each orbit, the fixed-orientation mean-template coefficients $\bar a_{\ell m}$ and their power $C_\ell^{\rm tpl}$ vanish for $\ell=1,2,3,5,7,9,\ldots$, whereas the monopole and all even multipoles except $\ell=2$ are allowed.  The forbidden set follows by restricting the spherical-harmonic representations of $O(3)$ to $O_h$ and is independent of the compactification scale.  It does not impose zeros on a stochastic realization or on a general centered covariance.  The amplitudes of the allowed template multipoles are not universal: they depend on the shell, binning window, and transfer weights.  This distinction between a robust template mask and shell-dependent amplitudes is central for data analysis.

We finally connect the intrinsic topology templates to PTA anisotropy analyses.  PTA searches already express anisotropic SGWB power in spherical harmonics or pixels and project those maps through generalized overlap-reduction functions \cite{Mingarelli2013Anisotropy,TaylorGair2013,PolTaylorRomano2022,SureshAinMitra2021}.  The $T^3$ calculation supplies a restricted cubic-harmonic subspace within that general anisotropy model.  Related SGWB anisotropy formalisms and applications include astrophysical source maps and cosmological backgrounds \cite{TaylorHaasterenSesana2020,JenkinsSakellariadou2018,Cui2023,Malhotra2023,JiangSaitoZhang2026}.  We express the topology signal as a PTA response vector.  An Earth-term calculation displays its pair-correlation structure, a finite-bin bound quantifies the allowed template amplitude at a cosmologically viable cubic scale, and a center-frequency, fixed-effective-noise Fisher forecast evaluates the $\ell=4$ response for the public 67-pulsar NANOGrav configuration.  Together, these results provide a quantitative interface between compact-topology templates and PTA likelihood analyses.

\section{Theoretical framework}\label{sec:framework}

\textit{Units and conventions.---}We set $c=1$ in analytic expressions and restore $c$ in numerical estimates.  The metric signature is $(+,-,-,-)$, $a_0=1$ today, and a prime denotes differentiation with respect to conformal time $\eta$.  We take $e^A_{ij}e^{B\,ij}=2\delta^{AB}$ and define $P_T=P_++P_\times$ by Eq.~(\ref{eq:continuum-variance}); for an unpolarized background $P_+=P_\times=P_T/2$.  The scalar coefficient of polarization $A$ then carries $P_A/2$, so its tensor contraction contributes $P_A$.  We use the standard polarization-summed one-sided strain PSD $S_h$; the trace-variance spectrum is $Q_h=2S_h$.

\textit{Tensor modes on a compact FLRW slice.---}Consider
\begin{equation}
 ds^2=a^2(\eta)\left[d\eta^2-\gamma_{ij}dx^idx^j\right],
 \label{eq:metric}
\end{equation}
where $\gamma_{ij}$ is the metric on a compact constant-curvature spatial manifold $M$.  In transverse-traceless gauge the tensor perturbation obeys
\begin{equation}
 h_{ij}^{\prime\prime}+2{\cal H}h_{ij}^{\prime}+{\cal D}_{\rm gw}h_{ij}=0,
 \label{eq:tensor-equation}
\end{equation}
with ${\cal H}=a'/a$.  On a flat torus, ${\cal D}_{\rm gw}=-\nabla^2$.  On a curved constant-curvature space the tensor propagation operator differs both from the scalar Laplacian and from the tensor Laplace-Beltrami eigenvalue by curvature terms.

Because $M$ is compact, the tensor propagation operator has a discrete spectrum,
\begin{equation}
 {\cal D}_{\rm gw}\Phi^{(a)}_{ij}=K_a^2\Phi^{(a)}_{ij},\qquad
 \int_M d^3x\sqrt{\gamma}\,\Phi_{ij}^{(a)*}\Phi^{(b)ij}=\delta_{ab}.
 \label{eq:eigenbasis}
\end{equation}
Expanding
\begin{equation}
 h_{ij}(\eta,\mathbf{x})=\sum_a h_a(\eta)\Phi_{ij}^{(a)}(\mathbf{x})
 \label{eq:mode-expansion}
\end{equation}
gives
\begin{equation}
 h_a^{\prime\prime}+2{\cal H}h_a^{\prime}+K_a^2h_a=0.
 \label{eq:mode-equation}
\end{equation}
The symbol $K_a$ denotes the dynamical comoving wavenumber that enters the oscillator equation and the observed line frequency.  For flat space it is the ordinary magnitude of the wave vector.  For $S^3$ it is not identical to the eigenvalue of the tensor Laplacian, as discussed below.

\textit{Compact-space normalization.---}The continuum flat-space tensor variance is written as
\begin{equation}
 \langle h_{ij}h^{ij}\rangle=\int d\ln K\,P_T(K)T_h^2(K),
 \label{eq:continuum-variance}
\end{equation}
with the polarization convention stated above.  The logarithmic integral is equivalently
\begin{equation}
 \int d\ln K\,P_T(K)T_h^2(K)
 =\int \frac{d^3K}{(2\pi)^3}\frac{2\pi^2}{K^3}P_T(K)T_h^2(K).
 \label{eq:kminus3}
\end{equation}
Indeed, $d^3K=4\pi K^2dK$, so the right-hand side equals $\int dK/K\,P_TT_h^2$.  Thus a compact sum over non-polarization spatial states $\alpha$ with polarization degeneracy $g_\alpha$ is
\begin{equation}
 \langle h_{ij}h^{ij}\rangle_M
 =\frac{1}{V_M}\sum_\alpha \frac{g_\alpha}{2}
 \frac{2\pi^2}{K_\alpha^3}P_T(K_\alpha)T_h^2(K_\alpha),
 \label{eq:discrete-variance}
\end{equation}
where $V_M=\int_Md^3x\sqrt{\gamma}$.  For a torus vector $g_\alpha=2$, so the two contributions $P_T/2$ recover one polarization-summed $P_T$.  For $S^3$, whose degeneracy already counts both polarizations, $d_n/2$ likewise avoids double counting.  Omitting $2\pi^2/K_\alpha^3$ fails to recover the flat continuum limit.

Let $Q_h$ denote the one-sided spectral density of the trace variance, so that $\langle h_{ij}h^{ij}\rangle=\int_0^\infty df\,Q_h(f)=2\int_0^\infty df\,S_h(f)$.  For a finite frequency bin, or for a smoothed line plot, we replace the delta functions by a normalized window $W_\Delta(f-f_\alpha)$ with $\int df\,W_\Delta(f)=1$.  The PTA-convention strain spectrum is then
\begin{equation}
 S_h(f)=\frac{1}{2V_M}\sum_\alpha \frac{g_\alpha}{2}
 \frac{2\pi^2}{K_\alpha^3}P_T(K_\alpha)T_h^2(K_\alpha)W_\Delta(f-f_\alpha),
 \label{eq:Sh-corrected}
\end{equation}
where $f_\alpha=K_\alpha/(2\pi a_0)$ in units with $c=1$.  With this one-sided strain convention,
\begin{equation}
 \Omega_{\rm GW}(f)=\frac{2\pi^2}{3H_0^2}f^3S_h(f).
 \label{eq:omega-Sh}
\end{equation}
In the flat continuum limit these definitions give
\begin{equation*}
 S_h^{\rm flat}(f)=\frac{P_T(K)T_h^2(K)}{2f},\qquad
 \Omega_{\rm GW}^{\rm flat}(f)=\frac{1}{12}
 \left(\frac{2\pi f}{H_0}\right)^2P_T(K)T_h^2(K),
\end{equation*}
which fixes the absolute convention used throughout.  The factor $1/2$ in Eq.~(\ref{eq:Sh-corrected}) converts the trace-variance spectrum $Q_h$ to $S_h$ and is distinct from the polarization-counting factor $g_\alpha/2$.

\textit{Transfer function.---}The present-day tensor amplitude is modeled with the standard analytic transfer envelope
\begin{equation}
 T_h^2(K)=\Omega_m^2\left[\frac{3j_1(K\eta_0)}{K\eta_0}\right]^2
 \left[1+1.36\frac{K}{K_{\rm eq}}+2.50\left(\frac{K}{K_{\rm eq}}\right)^2\right],
 \label{eq:transfer}
\end{equation}
with optional free-streaming and relativistic-degree-of-freedom corrections for absolute primordial forecasts \cite{PritchardKamionkowski2005,BoyleSteinhardt2008}.  These corrections are omitted from the common test weight used in the geometric spectrum diagnostic below.  Because they are radial functions of $K$, they can rescale complete-orbit weights and modify allowed amplitudes across a broad window, but they do not change the $O_h$-forbidden set.  The numerical spectra use the oscillation-averaged high-frequency form
\begin{equation}
 \overline{T}_h^2(K)=\Omega_m^2\frac{9}{2(K\eta_0)^4}
 \left[1+1.36\frac{K}{K_{\rm eq}}+2.50\left(\frac{K}{K_{\rm eq}}\right)^2\right].
 \label{eq:transfer-envelope}
\end{equation}
For $K\gg K_{\rm eq}$, Eq.~(\ref{eq:transfer-envelope}) scales as $K^{-2}$.  Since $\Omega_{\rm GW}\propto K^2P_T(K)T_h^2(K)$, a scale-invariant primordial spectrum produces an approximately constant flat reference in $\Omega_{\rm GW}$ for radiation-entry modes.

\textit{Directional energy density.---}For a stochastic realization, expand the direction-dependent energy density and define its mean coefficients, centered covariance, realization power, and mean-template power by
\begin{equation}
\begin{aligned}
 \Omega_{\rm GW}(f,\hat{\mathbf n})
 &=\sum_{\ell m}a_{\ell m}(f)Y_{\ell m}(\hat{\mathbf n}),\qquad
 \bar a_{\ell m}(f)\equiv\langle a_{\ell m}(f)\rangle,\\
 \delta a_{\ell m}(f)&\equiv a_{\ell m}(f)-\bar a_{\ell m}(f),\\
 \Sigma_{\ell m,\ell'm'}(f,f')&\equiv
 \langle\delta a_{\ell m}(f)\delta a^*_{\ell'm'}(f')\rangle,\\
 \widehat C_\ell(f)&\equiv\frac{1}{2\ell+1}\sum_m|a_{\ell m}(f)|^2,\qquad
 C_\ell^{\rm tpl}(f)\equiv\frac{1}{2\ell+1}\sum_m|\bar a_{\ell m}(f)|^2,\\
 \left\langle\widehat C_\ell(f)\right\rangle
 &=C_\ell^{\rm tpl}(f)+\frac{1}{2\ell+1}
 \sum_m\Sigma_{\ell m,\ell m}(f,f).
\end{aligned}
 \label{eq:Cl-def}
\end{equation}
For a statistically isotropic centered covariance,
$\Sigma_{\ell m,\ell'm'}(f,f')=C_\ell^{\rm cov}(f,f')
\delta_{\ell\ell'}\delta_{mm'}$.  If the mean is also rotationally invariant, then $\bar a_{\ell m}=0$ and $C_\ell^{\rm tpl}=0$ for $\ell>0$, but neither $C_\ell^{\rm cov}$ nor the realization-dependent $\widehat C_\ell$ is required to vanish.

\subsection{$T^3$ topology: cubic selection rules}\label{sec:T3}

For a cubic flat 3-torus of side length $L$,
\begin{equation}
 \mathbf{K}_{\mathbf n}=\frac{2\pi}{L}(n_1,n_2,n_3),\qquad
 \mathbf n\in\mathbb{Z}^3\setminus\{0\}.
 \label{eq:T3-k}
\end{equation}
The fixed-orientation, orbit-averaged angular template in a finite shell is
\begin{equation}
 \bar\rho(\hat{\mathbf n})=\sum_{\mathbf n\in {\rm shell}}\bar w_{\mathbf n}\delta^{(2)}(\hat{\mathbf n}-\widehat{\mathbf K}_{\mathbf n}),
 \label{eq:rhoT3}
\end{equation}
where $\bar w_{\mathbf n}$ includes the primordial spectrum, transfer, and frequency window.  We assume an equal-sided torus, complete $O_h$ orbits, and an $O_h$-invariant primordial covariance and weighting operator, so the weights are equal within each orbit.  A diagonal covariance and radial spectrum, transfer, and window are sufficient; different complete orbits may have different weights.

For a mean template satisfying these conditions, $\bar\rho$ is $O_h$ invariant.  Under restriction of the spherical-harmonic representation of $O(3)$ to $O_h$, only angular momenta for which $D^{(\ell)}$ contains the fully symmetric representation $A_{1g}$ can contribute to $\bar a_{\ell m}$ and $C_\ell^{\rm tpl}$.  The low-order branchings are \cite{Hamermesh1962,Riazuelo2004}
\begin{align}
D^{(0)}&\to A_{1g},\nonumber\\
D^{(1)}&\to T_{1u},\nonumber\\
D^{(2)}&\to E_g\oplus T_{2g},\nonumber\\
D^{(3)}&\to A_{2u}\oplus T_{1u}\oplus T_{2u},\nonumber\\
D^{(4)}&\to A_{1g}\oplus E_g\oplus T_{1g}\oplus T_{2g},\nonumber\\
D^{(5)}&\to E_u\oplus 2T_{1u}\oplus T_{2u},\nonumber\\
D^{(6)}&\to A_{1g}\oplus A_{2g}\oplus E_g\oplus T_{1g}\oplus 2T_{2g}.
\label{eq:branching}
\end{align}
Equivalently,
\begin{equation}
 m_\ell(A_{1g})=\frac{1}{|O_h|}\sum_{g\in O_h}\chi_\ell(g)
 =\frac{1+(-1)^\ell}{48}
 \left[(2\ell+1)+8\chi_\ell\!\left(\frac{2\pi}{3}\right)+6\chi_\ell\!\left(\frac{\pi}{2}\right)+9\chi_\ell(\pi)\right],
 \label{eq:character-average}
\end{equation}
where
\begin{equation}
 \chi_\ell(\theta)=\frac{\sin[(\ell+1/2)\theta]}{\sin(\theta/2)}.
 \label{eq:so3-character}
\end{equation}
Equation~(\ref{eq:character-average}) gives
\begin{equation}
 m_\ell(A_{1g})>0\quad {\rm for}\quad \ell=0,4,6,8,10,12,14,16,18,\ldots,
 \label{eq:allowed-ells}
\end{equation}
whereas
\begin{equation}
 m_\ell(A_{1g})=0\quad {\rm for}\quad \ell=1,2,3,5,7,9,11,13,15,17,\ldots.
 \label{eq:forbidden-ells}
\end{equation}
Consequently, $\bar a_{\ell m}=0$ and $C_\ell^{\rm tpl}=0$ whenever $m_\ell(A_{1g})=0$.  Odd template multipoles vanish by inversion symmetry, and the absence of the template quadrupole is the characteristic low-order cubic constraint.  The multiplicity is not always one: for example $m_{12}=m_{16}=m_{18}=m_{20}=2$.  Thus a general cubic template should allow more than one independent cubic harmonic at sufficiently high $\ell$.

For a specified shell the normalized angular power is obtained directly from the addition theorem,
\begin{equation}
 \frac{C_\ell^{\rm tpl}}{C_0^{\rm tpl}}=\frac{\sum_{i,j}\bar w_i\bar w_jP_\ell(\hat{\mathbf K}_i\cdot\hat{\mathbf K}_j)}{(\sum_i\bar w_i)^2}.
 \label{eq:Cl-legendre}
\end{equation}
This expression verifies the exact mean-template gaps for complete cubic shells and also shows why the allowed template amplitudes are shell dependent.  In broad smooth frequency windows many lattice shells contribute, and the normalized allowed anisotropies can decrease as the directions approach an isotropic continuum.  The group theory fixes the template mask, not the amplitude.

The cubic selection rule characterizes the orbit-averaged mean template under the complete-orbit and within-orbit $O_h$-invariance conditions stated above.  A stochastic realization can carry $\widehat C_\ell$ at template-forbidden multipoles through its centered fluctuations, while correlations or weights that break the within-orbit $O_h$ symmetry populate a more general angular spectrum; different weights for distinct complete orbits preserve the mask.  A rectangular $T^3$ instead belongs to the smaller point group $D_{2h}$ and generally admits a quadrupole.  At fixed orientation, rotations mix only the $m$ components within each $\ell$, whereas a Haar average over orientations yields a monopole ensemble mean.  The observable cubic component is therefore identified statistically by fitting its allowed mean-template subspace and orientation.

\subsection{$S^3$ topology: tensor spectrum and finite-mode variance}\label{sec:S3}
For a 3-sphere with comoving curvature radius $R$,
\begin{equation}
 ds^2=a^2(\eta)\left[d\eta^2-R^2\left(d\chi^2+\sin^2\chi\,d\theta^2+\sin^2\chi\sin^2\theta\,d\phi^2\right)\right].
 \label{eq:S3metric}
\end{equation}
The physical TT tensor harmonics are labeled by $n\geq3$ and satisfy \cite{RubinOrdonez1984,Tomita1982}
\begin{equation}
 -\nabla^2Q_{ij}^{nlms}=q_n^2Q_{ij}^{nlms},\qquad
 q_n^2=\frac{n^2-3}{R^2}.
 \label{eq:S3-laplacian}
\end{equation}
The tensor propagation equation contains the curvature term appropriate to TT rank-2 perturbations.  For $S^3$,
\begin{equation}
 {\cal D}_{\rm gw}Q_{ij}^{nlms}=K_n^2Q_{ij}^{nlms},\qquad
 K_n^2=q_n^2+\frac{2}{R^2}=\frac{n^2-1}{R^2}.
 \label{eq:S3-dynamical}
\end{equation}
It is $K_n$, not $q_n$, that enters the oscillator equation, the transfer function, and the observed line frequency.

For each $n$, the internal angular labels have $\ell=2,3,\ldots,n-1$ and $m=-\ell,\ldots,\ell$, with two tensor polarizations.  Hence the polarization-counting degeneracy is
\begin{equation}
 d_n=2\sum_{\ell=2}^{n-1}(2\ell+1)=2(n^2-4).
 \label{eq:S3deg}
\end{equation}
The first physical tensor mode is $n=3$, with $q_3^2=6/R^2$, $K_3^2=8/R^2$, and $d_3=10$.

With the polarization-summed convention for $P_T$, and with $d_n$ already counting both tensor polarizations, the compact $S^3$ line spectrum is
\begin{equation}
 S_h^{S^3}(f)=\frac{1}{2}\frac{1}{2\pi^2R^3}\sum_{n=3}^\infty \frac{d_n}{2}
 \frac{2\pi^2}{K_n^3}P_T(K_n)T_h^2(K_n)W_\Delta(f-f_n),
 \label{eq:S3-spectrum}
\end{equation}
where
\begin{equation}
 f_n=\frac{K_n}{2\pi a_0}=\frac{\sqrt{n^2-1}}{2\pi Ra_0}.
 \label{eq:S3-frequency}
\end{equation}
To compare the first $S^3$ tensor line with the torus fundamental frequency $c/L$, we choose
\begin{equation}
 R=\frac{\sqrt{8}}{2\pi}L,
 \label{eq:matching}
\end{equation}
so that $f_3^{S^3}=f_{(1,0,0)}^{T^3}=c/L$.  This matching gives
\begin{equation}
 \frac{V_{S^3}}{V_{T^3}}=\frac{2\pi^2R^3}{L^3}=\frac{4\sqrt{2}}{\pi}\simeq1.8006.
 \label{eq:volume-ratio}
\end{equation}

The maximal symmetry of $S^3$ makes its ensemble-mean template rotationally invariant, with $\bar a_{\ell m}=0$ and $C_\ell^{\rm tpl}=0$ for $\ell>0$.  Its centered covariance and realization-dependent $\widehat C_\ell$ can nevertheless contain finite-mode power.  A local WKB directional representation provides an additional description at $n\gg1$, while the lowest modes retain their character as global standing waves.  Our $S^3$ comparison therefore uses the tensor line spectrum and a mode-counting estimate of finite-mode variance, with the local directional construction restricted to its high-$n$ regime.

The finite-mode content follows directly from mode counting.  For a frequency bin $(f-\Delta f/2,f+\Delta f/2)$ at large $n$,
\begin{equation}
 N_{\rm modes}(f,\Delta f)=\sum_{n\in {\rm shell}}d_n
 \simeq2\int_{n_-}^{n_+}n^2dn
 =\frac{2}{3}(n_+^3-n_-^3),
 \label{eq:Nmodes}
\end{equation}
with $n_\pm\simeq2\pi f_\pm R/c$.  For a narrow bin,
\begin{equation}
 N_{\rm modes}\simeq16\pi^3\frac{f^2\Delta f}{c^3}R^3,
 \label{eq:Nmodes-narrow}
\end{equation}
To translate this mode count into an angular-variance estimate, let the shell contain identically normalized, statistically independent contributions $X_a$ with common mean and fractional variance $\kappa_\ell$, weighted by $w_a$.  Their fractional variance is then
\begin{equation}
 \frac{{\rm Var}(\sum_a w_aX_a)}{\langle\sum_a w_aX_a\rangle^2}
 =\frac{\kappa_\ell}{N_{\rm eff}},\qquad
 N_{\rm eff}\equiv\frac{(\sum_a w_a)^2}{\sum_a w_a^2}.
 \label{eq:S3-scaling}
\end{equation}
For equal weights and comparable independent contributions, $N_{\rm eff}=N_{\rm modes}\propto R^3$, and the corresponding covariance contribution scales as $N_{\rm eff}^{-1}$.  Thus $N_{\rm modes}\propto R^3$ is the large-$n$ mode-counting result, while the angular-variance scaling inherits the independence and comparable-weight assumptions used in Eq.~(\ref{eq:S3-scaling}).

\section{Numerical results and PTA projection}\label{sec:numerics}

\begin{figure}[H]
\includegraphics[width=\textwidth]{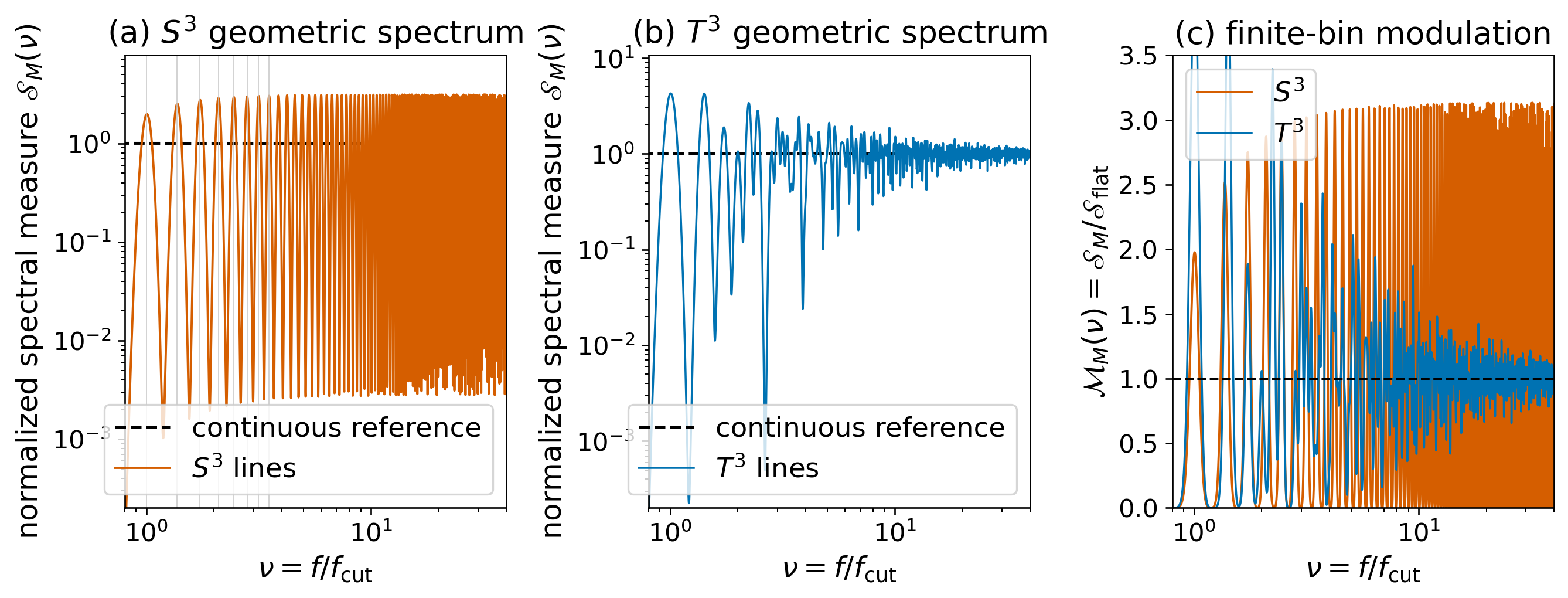}
\caption{Common-weight geometric spectral diagnostic, with the continuous reference normalized at $\nu_*=10$.  (a) $S^3$ line measure for the matching value $R=0.9003\,{\rm Mpc}$, using the dynamical tensor frequency $K_n=\sqrt{n^2-1}/R$; the first eight tensor lines are indicated by gray vertical markers.  (b) $T^3$ line measure for $L=2\,{\rm Mpc}$.  (c) Finite-bin modulation $\mathcal M_M=\mathscr S_M/\mathscr S_{\rm flat}$.  All panels use the same radial test weight and include the line-wise $(\nu/\nu_i)^3$ finite-window factor, thereby isolating the compact line geometry under a shared kernel.}
\label{fig:spectrum}
\end{figure}

\textit{Common-weight spectral diagnostic.---}Figure~\ref{fig:spectrum} compares the compact line geometry under a common radial test weight.  We use $L=2\,{\rm Mpc}$ and the dynamical $S^3$ matching radius $R=\sqrt{8}L/(2\pi)=0.9003\,{\rm Mpc}$, giving
\begin{equation}
 f_{\rm cut}=\frac{c}{L}=4.86\times10^{-15}\,{\rm Hz}.
 \label{eq:fcut}
\end{equation}
The common kernel is the oscillation-averaged transfer envelope evaluated with $H_0=67.4\,{\rm km\,s^{-1}\,Mpc^{-1}}$, $\Omega_m=0.315$, and $\Omega_r=9.2\times10^{-5}$; it has $f_{\rm cut}/f_{\rm eq}\simeq3.0\times10^2$ \cite{Planck2018Parameters}.  This shared kernel isolates the topology-controlled line positions, degeneracies, and finite-window structure.  If $R=0.9003\,{\rm Mpc}$ is interpreted as the curvature radius of a closed FLRW background, an absolute spectrum would require the corresponding background-consistent transfer function.

We normalize the continuous reference by $\mathscr S_{\rm flat}(\nu_*)=1$ at $\nu_*=10$ and obtain each compact measure by replacing the continuous radial density with the compact-state sum.  Figure~\ref{fig:spectrum} uses the normalized Gaussian window $W_\nu(x)=\exp[-x^2/(2\sigma_\nu^2)]/(\sqrt{2\pi}\sigma_\nu)$ with $\sigma_\nu=0.045$.  For a normalized dimensionless window $W_\nu$,
\begin{equation*}
 \mathscr S_M(\nu)\ \propto\ \sum_i g_i\,\overline T_h^2(K_i)
 \left(\frac{\nu}{\nu_i}\right)^3W_\nu(\nu-\nu_i),\qquad
 W_f(f-f_i)=\frac{1}{f_{\rm cut}}W_\nu(\nu-\nu_i),
\end{equation*}
where $g_i$ includes the compact-state degeneracy and volume normalization.  The line-wise $(\nu/\nu_i)^3$ factor follows when the windowed strain spectrum is converted to $f^3S_h$; the window Jacobian cancels from the discrete-to-continuous ratio.

The $S^3$ line positions are
\begin{equation}
 \nu_n\equiv\frac{f_n}{f_{\rm cut}}=\frac{\sqrt{n^2-1}}{\sqrt{8}},\qquad n=3,4,5,\ldots,
 \label{eq:S3-nu}
\end{equation}
whereas the $T^3$ lines occur at
\begin{equation}
 \nu_{\mathbf n}=\sqrt{n_1^2+n_2^2+n_3^2}.
 \label{eq:T3-nu}
\end{equation}
The peak locations are fixed by topology and by the chosen matching convention.  The peak heights depend on the degeneracies, volume normalization, smoothing window, and common transfer weight.  The modulation $\mathcal M_M(\nu)=\mathscr S_M(\nu)/\mathscr S_{\rm flat}(\nu)$ characterizes the specified finite bin and matching convention.

\begin{figure}[H]
\includegraphics[width=\textwidth]{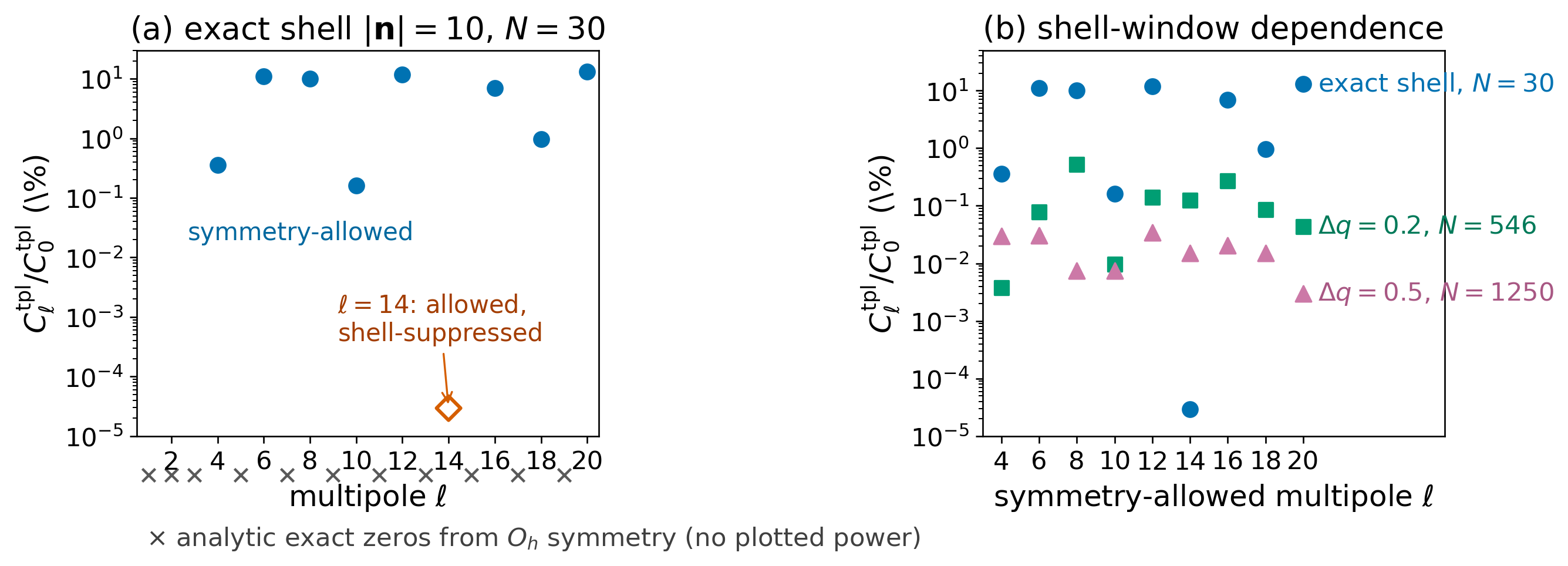}
\caption{$T^3$ orbit-averaged template-power diagnostic.  (a) Normalized template power $C_\ell^{\rm tpl}/C_0^{\rm tpl}$ for the exact cubic shell $n_1^2+n_2^2+n_3^2=100$.  Gray crosses below the logarithmic plotting frame identify analytic $O_h$ zeros and do not represent assigned positive power.  The distinct open diamond at $\ell=14$ is symmetry-allowed but accidentally suppressed by this shell.  (b) Dependence of the allowed template multipoles on radial window width.  Symbols are evaluated only at the discrete multipoles and connecting interpolation is not implied.  The template gaps are symmetry protected under the complete-orbit assumptions, while the allowed amplitudes require a specified window function.}
\label{fig:angular}
\end{figure}

\textit{Angular template power.---}Figure~\ref{fig:angular} isolates the robust $T^3$ mean-template selection rule.  The exact shell $n_1^2+n_2^2+n_3^2=100$ contains 30 vectors: the six permutations and signs of $(10,0,0)$ and the 24 permutations and signs of $(8,6,0)$.  Equation~(\ref{eq:Cl-legendre}) gives zero template power for every symmetry-forbidden multipole; in the calculation shown, the corresponding numerical values through $\ell=20$ lie below the adopted roundoff threshold.  The allowed template multipoles are shell dependent.  Broadening the shell to $|\mathbf n|=10\pm0.2$ includes 546 vectors, and broadening to $|\mathbf n|=10\pm0.5$ includes 1250 vectors; the allowed amplitudes are then substantially reduced or rearranged.

\textit{Cosmological scaling.---}The scale $L=2\,{\rm Mpc}$ resolves the line spectra in the plotted frequency range.  At PTA frequencies, $f\sim10^{-9}$--$10^{-7}\,{\rm Hz}$ corresponds to $\nu\sim10^5$--$10^7$ for this value of $L$, where the individual lines are unresolved; cosmologically viable fundamental domains further increase the mode density.  To quantify this finite-bin regime, we adopt the representative near-boundary cubic scale $L=28\,{\rm Gpc}$ \cite{Planck2015Topology}.  For the five lowest bins of a $T_{\rm span}=16.03\,{\rm yr}$ data set, let $f_k=k/T_{\rm span}$, $\Delta\nu=L/(cT_{\rm span})$, and
\begin{equation*}
 a_k=(k-\tfrac12)\Delta\nu,\qquad
 b_k=(k+\tfrac12)\Delta\nu,\qquad
 N_{\rm vec}^{(0)}=\frac{4\pi}{3}(b_k^3-a_k^3).
\end{equation*}
The last quantity is the continuum lattice-vector count: $\mathbf n$ and $-\mathbf n$ are included as separate vectors, whereas an independent real-field mode count would pair them.  The exact number $N_{\rm shell}$ of nonempty integer squared radii in each bin follows by excluding integers of the form $4^r(8s+7)$.

For a top-hat strain-PSD bin, the scale-invariant radiation-entry weight is $w(\nu)\propto\nu^{-5}$.  Enclose each lattice point in a unit cube of half diagonal $d=\sqrt3/2$, set $\mu=5/(a_k-d)$, and define $I_-=4\pi\int_{a_k+d}^{b_k-d}\nu^2w(\nu)d\nu$ and $B_w=4\pi(\int_{a_k-d}^{a_k+d}+\int_{b_k-d}^{b_k+d})\nu^2w(\nu)d\nu$.  The cell discrepancy then gives the deterministic bound
\begin{equation*}
 \epsilon_\ell\equiv
 \sqrt{(2\ell+1)\frac{C_\ell^{\rm tpl}}{C_0^{\rm tpl}}}
 \leq\sqrt{2\ell+1}\left[
 \frac{d\sqrt{\ell(\ell+1)}}{a_k-d}
 +(e^{\mu d}-1)+e^{\mu d}\frac{B_w}{I_-}\right].
\end{equation*}
Table~\ref{tab:cosmo-scale} shows that the complete-orbit forbidden multipoles remain exactly zero, while the allowed mean-template amplitudes are bounded at $10^{-8}$--$10^{-9}$.  The quoted $\epsilon_\ell$ values are conservative deterministic cell-discrepancy upper bounds.

\begin{table}[t]
\caption{Finite-bin cubic-template bounds for $L=28\,{\rm Gpc}$ and $T_{\rm span}=16.03\,{\rm yr}$.  Parentheses in the third and fifth columns give the exact nonempty-shell count $N_{\rm shell}$ and $\epsilon_8^{\rm max}$, respectively.  The vector count includes $\pm\mathbf n$; the $\epsilon_\ell$ values use $w\propto\nu^{-5}$ and are deterministic upper bounds.}
\label{tab:cosmo-scale}
\begin{ruledtabular}
\begin{tabular}{ccccc}
$k$ & $f_k$ (nHz) & $N_{\rm vec}^{(0)}\;(N_{\rm shell})$ & $\epsilon_4^{\rm max}$ & $\epsilon_6^{\rm max}\;(\epsilon_8^{\rm max})$\\
1 & 1.9768 & $2.517\times10^{30}\;(5.409\times10^{19})$ & $1.290\times10^{-8}$ & $1.770\times10^{-8}\;(2.275\times10^{-8})$\\
2 & 3.9536 & $9.488\times10^{30}\;(1.082\times10^{20})$ & $5.190\times10^{-9}$ & $6.972\times10^{-9}\;(8.810\times10^{-9})$\\
3 & 5.9304 & $2.111\times10^{31}\;(1.623\times10^{20})$ & $3.760\times10^{-9}$ & $4.960\times10^{-9}\;(6.174\times10^{-9})$\\
4 & 7.9072 & $3.737\times10^{31}\;(2.164\times10^{20})$ & $3.174\times10^{-9}$ & $4.129\times10^{-9}\;(5.081\times10^{-9})$\\
5 & 9.8840 & $5.828\times10^{31}\;(2.705\times10^{20})$ & $2.858\times10^{-9}$ & $3.679\times10^{-9}\;(4.487\times10^{-9})$\\
\end{tabular}
\end{ruledtabular}
\end{table}

\subsection{Projection onto PTA anisotropy observables}\label{sec:pta}

The cubic template can be projected directly into the standard PTA anisotropy formalism.  Let $S_h(f)$ be the all-sky, polarization-summed one-sided strain PSD defined in Eq.~(\ref{eq:Sh-corrected}).  We define a normalized directional PSD and a monopole-subtracted shell template by
\begin{equation}
\begin{aligned}
 P_{\rm dir}(f,\hat\Omega)
 &=\frac{S_h(f)}{4\pi}\left[1+\alpha(f)\tau(f,\hat\Omega;{\cal R})\right],\\
 \rho_N(f,\hat\Omega;{\cal R})
 &=\frac{\sum_i\bar w_i(f)\delta^{(2)}(\hat\Omega-{\cal R}\hat K_i)}{\sum_i\bar w_i(f)},\\
 \tau(f,\hat\Omega;{\cal R})
 &=4\pi\rho_N(f,\hat\Omega;{\cal R})-1
 =\sum_{\ell>0,m}p^{T^3}_{\ell m}(f,{\cal R})Y_{\ell m}(\hat\Omega),
 \qquad \int d^2\hat\Omega\,\tau=0.
\end{aligned}
 \label{eq:sky-template}
\end{equation}
Here $\alpha$ is the overall amplitude for a fixed, normalized template shape and ${\cal R}\in SO(3)$ is the orientation of the cubic fundamental domain.  With the shell normalization in Eq.~(\ref{eq:sky-template}), $\alpha=0$ is isotropic and $\alpha=1$ is the normalized shell distribution.  The coefficients $p^{T^3}_{\ell m}$ are normalized versions of the fixed-orientation, orbit-averaged mean coefficients introduced above.  They obey
\begin{equation}
 p^{T^3}_{\ell m}=0\qquad {\rm unless}\qquad m_\ell(A_{1g})>0.
 \label{eq:pta-mask}
\end{equation}
A general shell-window model should allow all independent cubic harmonics.  To avoid a redundant scale parameter, write
\begin{equation}
 \alpha(f)p^{T^3}_{\ell m}(f,{\cal R})=
 \sum_{r=1}^{m_\ell(A_{1g})} A_{\ell r}(f)c_{\ell m}^{(r),{\rm cubic}}({\cal R}),
 \qquad \ell\in {\cal A},
 \label{eq:cubic-template}
\end{equation}
with ${\cal A}=\{4,6,8,10,12,\ldots\}$; the coefficients vanish outside this set.  The index $r$ is essential from $\ell=12$ onward.  Thus one fits either a fixed shape $p_{\ell m}^{T^3}$ with the single scale $\alpha$, or the free amplitudes $A_{\ell r}$, but not both parameterizations simultaneously.  For a specified discrete shell, Eq.~(\ref{eq:Cl-legendre}) selects one particular linear combination of the allowed cubic harmonics.

At fixed orientation and excluding the monopole, the free cubic subspace has 2 real amplitudes through $\ell_{\max}=6$, compared with 48 for a general real spherical-harmonic map; through $\ell_{\max}=16$ the corresponding counts are 9 and 288.  If the cubic orientation is unknown, three orientation angles are shared across frequency bins rather than repeated for each multipole.  A specified shell shape instead needs one amplitude per frequency bin plus the shared orientation.

\begin{figure}[H]
\includegraphics[width=\textwidth]{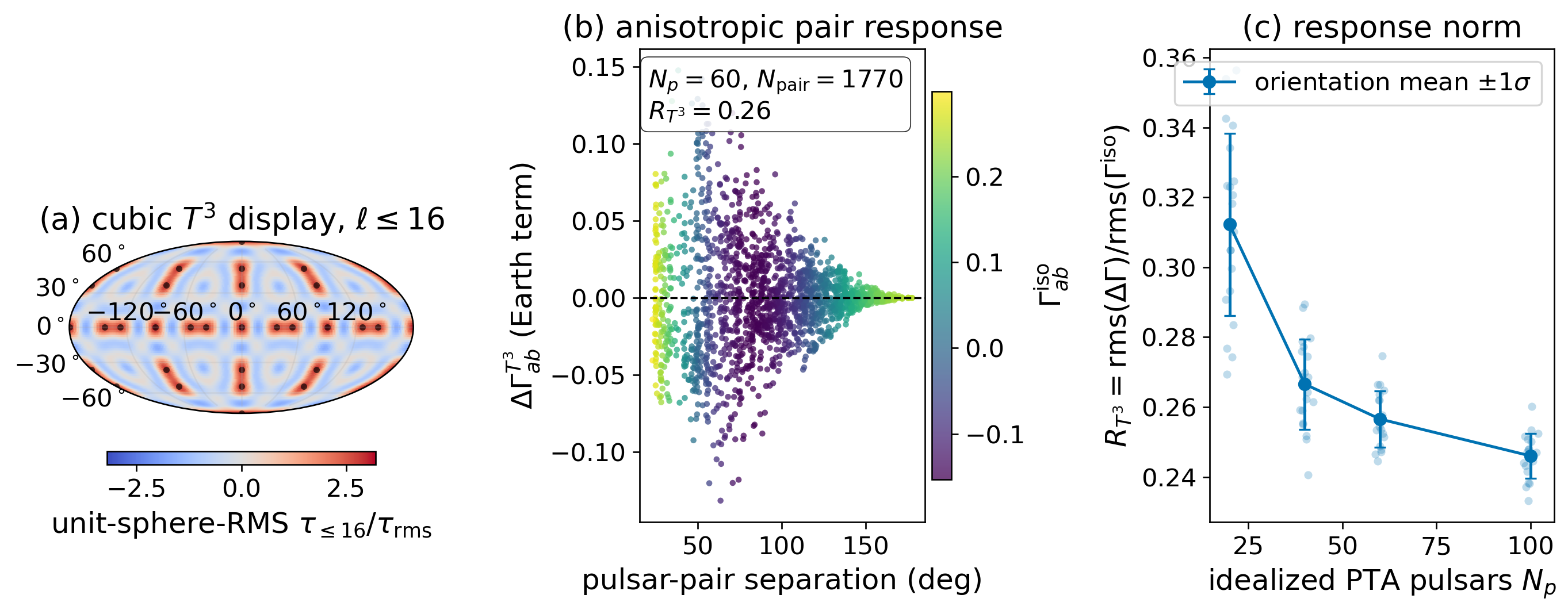}
\caption{PTA response projection of the $T^3$ cubic template.  (a) Harmonic-smoothed visualization of the exact shell $n_1^2+n_2^2+n_3^2=100$, truncated at $\ell\leq16$, with analytic zero monopole and unit sphere-area RMS; black points indicate the shell directions.  Panels (b,c) project the complete 30-direction equal-weight shell.  (b) Earth-term anisotropic pair-response correction $\Delta\Gamma_{ab}^{T^3}$ for an idealized 60-pulsar PTA, including the standard Hellings--Downs normalization factor $3/2$.  The scatter at fixed pulsar separation shows that the topology signal is a full generalized-overlap-reduction-function pattern that depends on individual pulsar directions, unlike a modified Hellings--Downs curve.  (c) Unit-amplitude response-projected template norm $R_{T^3}$ for idealized PTA sizes, averaged over fixed random cubic orientations.  The equal-pair-covariance, Earth-term, nearly uniform-sky construction isolates the response geometry.}
\label{fig:pta-projection}
\end{figure}

For positive frequencies, we define the one-sided cross PSD of timing residuals by \cite{HellingsDowns1983,RomanoCornish2017,Mingarelli2013Anisotropy,TaylorGair2013}
\begin{equation}
\begin{aligned}
 \langle \tilde r_a^*(f)\tilde r_b(f')\rangle
 &=\frac{1}{2}\delta(f-f')S^r_{ab}(f),\\
 S^r_{ab}(f)&=\frac{S_h(f)}{12\pi^2f^2}
 \left[\Gamma^{\rm iso}_{ab}+\alpha(f)\Gamma^{T^3}_{ab}(f,{\cal R})\right].
\end{aligned}
 \label{eq:pta-correlation}
\end{equation}
We take $\hat\Omega$ to be the gravitational-wave propagation direction.  In the Earth-term approximation,
\begin{equation}
 \Gamma^{\ell m}_{ab}=\frac{3}{8\pi}\int d^2\hat\Omega\,
 Y_{\ell m}(\hat\Omega)\sum_A F_a^A(\hat\Omega)F_b^A(\hat\Omega),
 \label{eq:gamma-lm}
\end{equation}
with
\begin{equation}
 F_a^A(\hat\Omega)=\frac{1}{2}\frac{\hat p_a^i\hat p_a^je^A_{ij}(\hat\Omega)}{1+\hat\Omega\cdot\hat p_a}.
 \label{eq:pta-antenna}
\end{equation}
If instead $\hat\Omega$ is defined as the source-position direction, the denominator changes sign.  With $\mathcal K_{ab}(\hat\Omega)=\sum_A F_a^A(\hat\Omega)F_b^A(\hat\Omega)$, the isotropic response in this convention is $\Gamma^{\rm iso}_{ab}=(3/8\pi)\int d^2\hat\Omega\,\mathcal K_{ab}(\hat\Omega)$.  The topology-projected response is
\begin{equation}
 \Gamma^{T^3}_{ab}(f,{\cal R})=\sum_{\ell m}p^{T^3}_{\ell m}(f,{\cal R})\Gamma^{\ell m}_{ab}.
 \label{eq:topo-orf}
\end{equation}
Equivalently, for a weighted discrete torus shell with directions $\hat K_i$,
\begin{equation}
 \Gamma^{T^3}_{ab}(f,{\cal R})=\frac{3}{2}\left[
 \frac{\sum_i\bar w_i(f)\mathcal K_{ab}({\cal R}\hat K_i)}{\sum_i\bar w_i(f)}
 -\frac{1}{4\pi}\int d^2\hat\Omega\,\mathcal K_{ab}(\hat\Omega)\right],
 \label{eq:direct-topo-orf}
\end{equation}
where the second term removes the monopole; Fig.~\ref{fig:pta-projection} uses the equal-weight special case.  The factor $3/2$ gives the standard Hellings--Downs normalization and cancels from the ratio in Eq.~(\ref{eq:response-norm}).

For a fixed orientation and template shape, let $\mathbf d_{\rm res}=\mathbf d-\mathbf m_{\rm iso}$ be the vector of measured pair cross spectra after subtraction of the isotropic model in the same bins, let $\mathbf N$ be the covariance matrix of $\mathbf d_{\rm res}$, and let $\mathbf t=[S_h/(12\pi^2f^2)]\boldsymbol{\Gamma}_{T^3}$ be the corresponding unit-$\alpha$ template vector.  The matched-filter estimator is
\begin{equation}
 \hat\alpha=
 \frac{\mathbf t^{T}\mathbf N^{-1}\mathbf d_{\rm res}}
 {\mathbf t^{T}\mathbf N^{-1}\mathbf t},
 \qquad
 \sigma_\alpha^{-2}=\mathbf t^{T}\mathbf N^{-1}\mathbf t.
 \label{eq:matched-filter}
\end{equation}
A finite PTA does not generally make the isotropic and cubic responses orthogonal in the $\mathbf N^{-1}$ inner product.  Uncertain monopole or foreground templates must therefore be fitted jointly with $\alpha$, or projected out in the same metric.  Equation~(\ref{eq:matched-filter}) is the known-isotropic-model special case.

Figure~\ref{fig:pta-projection} uses the exact shell $n_1^2+n_2^2+n_3^2=100$.  Panel (a) provides a harmonic-smoothed visualization through $\ell\leq16$ with analytic zero monopole and unit sphere-area RMS, while panels (b,c) project the complete 30-direction equal-weight shell.  We write $\Delta\Gamma_{ab}^{T^3}\equiv\Gamma_{ab}^{T^3}$ and use the standard Hellings--Downs factor $3/2$ in panel (b), as in Eq.~(\ref{eq:direct-topo-orf}).  The idealized PTA uses a nearly uniform Fibonacci sky, 900 equal-weight angular samples, and equal pair covariance.  The response norm is
\begin{equation}
 R_{T^3}=\frac{\left[\langle(\Delta\Gamma_{ab}^{T^3})^2\rangle_{a<b}\right]^{1/2}}
 {\left[\langle(\Gamma_{ab}^{\rm iso})^2\rangle_{a<b}\right]^{1/2}}.
 \label{eq:response-norm}
\end{equation}
Here $\langle X_{ab}\rangle_{a<b}=N_{\rm pair}^{-1}\sum_{a<b}X_{ab}$.  Figure~\ref{fig:pta-projection}(c) averages this scalar norm over 20 fixed random orientations.  The plotted $R_{T^3}$ is the unit-amplitude response-projected template norm, and the corresponding physical relative response is $|\alpha|R_{T^3}$.  It characterizes response geometry rather than sensitivity.

\textit{Real-array conditional benchmark.---}To evaluate how the intrinsic cubic amplitude projects through an observed PTA geometry, we use the NANOGrav 15-year gravitational-wave-analysis set of 67 pulsars, excluding J0614$-$3329, and the five frequencies in Table~\ref{tab:cosmo-scale} \cite{NANOGrav2023Anisotropy}.  The sky and distance metadata are associated with timing release v1.0.1, and the effective single-pulsar residual spectra and full-array sensitivity are from release v1.0.0 \cite{NANOGravTimingData,NANOGravSensitivityData}.  The released spectra incorporate white noise, the fitted common uncorrelated process, and significant single-pulsar red noise; we therefore use them without an additional common auto-power term.  In each bin we evaluate the residual PSD at $f_k=k/T_{\rm span}$ and use $\mathbf C_k=g_k\,\mathrm{diag}\{P^{\rm eff}_{a,k}\}$, with $g_k$ calibrated to the released full-array isotropic sensitivity.  This defines the isotropic-sensitivity-calibrated diagonal effective covariance used in the forecast.  Signal and foreground derivatives are off-diagonal and use the cross-correlation information.

For one proper complex positive-frequency coefficient per bin (two real quadratures), our convention is
\begin{equation*}
 F_{ij}=\sum_{k=1}^{5}{\rm Tr}\!\left[
 \mathbf C_k^{-1}\mathbf C_{k,i}
 \mathbf C_k^{-1}\mathbf C_{k,j}\right].
\end{equation*}
We marginalize one correlated isotropic supermassive-black-hole-binary amplitude with fixed $\gamma=13/3$.  The topology derivatives use the adopted fiducial topology monopole $\Omega_{\rm GW}^{\rm topo}=3.21\times10^{-17}$, generated from $P_T=7.6\times10^{-11}$ with the high-frequency transfer envelope above, and the nine orthonormal real $\ell=4$ harmonics.  Let $A_4$ multiply the aligned unit-RMS cubic harmonic relative to this topology monopole; foreground marginalization gives $\sigma_{A_4}=7.26\times10^7$.  The nine-mode Fisher calculation uses the Earth-term response matrices.  As a separate finite-distance diagnostic, we average the full pulsar factor $\kappa_a=1-\exp[-2\pi i fD_a(1+\hat\Omega\cdot\hat p_a)/c]$ across the first top-hat bin for the aligned unit-RMS cubic template using the adopted public distance metadata.  The resulting response differs from the Earth-term value by $1.73\times10^{-3}$.

Because the lattice result supplies a coefficient norm rather than a phase, we form a mode-optimized envelope for the network signal-to-noise ratio $\rho_4$ by maximizing over the real $\ell=4$ direction in each bin.  Omitting the foreground projection gives the largest Fisher information within this benchmark:
\begin{equation*}
 \rho_4^2\leq4\pi\sum_{k=1}^{5}
 (\epsilon_{4,k}^{\rm max})^2\lambda_{\max}(F_{4,k}).
\end{equation*}
Using the $\nu^{-5}$ strain-PSD-bin weights from Table~\ref{tab:cosmo-scale} gives $\rho_4<3.18\times10^{-16}$.  As a radial-weight sensitivity test, replacing $\nu^{-5}$ by $\nu^{-7}$ while retaining the same bin-center normalization and Earth-term response gives $\rho_4<4.40\times10^{-16}$.  We quote the larger value as the conditional mode-optimized forecast envelope across these two prescribed radial-weight choices.  Table~\ref{tab:pta-bound} summarizes the benchmark.

\begin{table}[t]
\caption{Conditional center-frequency, Earth-term, fixed-effective-noise $\ell=4$ Fisher benchmark for the public NANOGrav 15-year 67-pulsar configuration.}
\label{tab:pta-bound}
\begin{ruledtabular}
\begin{tabular}{ll}
Input or output & Adopted value or result\\
Array and bins & 67 pulsars; 2211 pairs; $T_{\rm span}=16.03$ yr; $k=1,\ldots,5$\\
Effective noise & public v1.0.0 spectra; $g_k=3.97,4.04,3.42,2.60,2.07$\\
Foreground nuisance & isotropic SMBHB amplitude; $\gamma=13/3$ fixed\\
Topology monopole & $\Omega_{\rm GW}^{\rm topo}=3.21\times10^{-17}$\\
Signal convention & bin-center residual PSD; Earth-term nine-mode Fisher response\\
Pulsar-term diagnostic & first bin, aligned template; response change $1.73\times10^{-3}$\\
Aligned cubic sensitivity & $\sigma_{A_4}=7.26\times10^7$\\
$\nu^{-5}$ forecast envelope & $\rho_4<3.18\times10^{-16}$\\
$\nu^{-7}$ radial-weight check & $\rho_4<4.40\times10^{-16}$ (fixed bin-center normalization)\\
\end{tabular}
\end{ruledtabular}
\end{table}

\section{Discussion and conclusion}

The compact-space normalization and the separation between tensor-Laplacian labels and dynamical tensor frequencies are essential for a consistent SGWB calculation.  With the $2\pi^2/K^3$ factor and the polarization-summed convention $Q_h=2S_h$, the flat limit is $\Omega_{\rm GW}=(1/12)(2\pi f/H_0)^2P_TT_h^2$.  For $S^3$, the tensor Laplacian eigenvalue $q_n^2=(n^2-3)/R^2$ is not the propagation frequency; the tensor wave equation gives $K_n^2=(n^2-1)/R^2$.

The central topology-specific result is the $T^3$ cubic mean-template selection rule.  At fixed orientation, complete $O_h$ orbits with group-invariant mean weights within each orbit give $\bar a_{\ell m}=0$ and $C_\ell^{\rm tpl}=0$ for the dipole, quadrupole, octupole, and all odd multipoles.  The centered covariance and a realization-dependent $\widehat C_\ell$ may contain power at these multipoles, while the allowed mean-template amplitudes depend on shell structure, binning, transfer weights, and detector projection.

The $S^3$ comparison probes a complementary aspect of compactness.  Its tensor spectrum and degeneracies determine the discrete line structure and mode counts, while maximal symmetry makes the ensemble mean rotationally invariant, with $\bar a_{\ell m}=0$ and $C_\ell^{\rm tpl}=0$ for $\ell>0$.  For statistically independent, comparably weighted contributions in a smooth shell, the conditional covariance contribution scales as $N_{\rm eff}^{-1}$.  This provides a finite-mode variance estimate under the stated shell statistics.

Matched-circle methods lose direct sensitivity when the fundamental domain exceeds the LSS diameter, whereas compact boundary conditions continue to restrict tensor eigenmodes, making the SGWB a complementary probe.  In PTA data, these restrictions define a cubic-harmonic subspace with nine real amplitudes through $\ell_{\max}=16$ at fixed orientation, versus 288 for a general real map, and three orientation angles shared across frequency bins.  These parameters can be fitted jointly with foreground, realization-variance, pulsar-term, timing-noise, and full-sky-response models.  Figure~\ref{fig:pta-projection} isolates the Earth-term response geometry, while the real-array benchmark supplies the fixed-noise detectability scale for the public 67-pulsar configuration.

Instrument-specific lattice-discrepancy estimates can sharpen the intrinsic $T^3$ bounds, while the full $S^3$ transverse-traceless tensor harmonics can connect mode counting to observable angular variance.  Embedding the cubic basis in a timing-residual likelihood would enable joint inference of orientation, higher cubic harmonics, noise, and foreground parameters.

In summary, compact topology produces two complementary SGWB signatures: discrete spectral structure and symmetry-restricted angular templates.  Finite-bin averaging renders the discrete spectral structure of cosmological-size domains unresolved in the PTA band, while the cubic mean-template selection rule retains an exact, low-dimensional angular structure.  For the adopted $L=28\,{\rm Gpc}$, primordial spectrum, window, and NANOGrav configuration, $\epsilon_4\leq1.29\times10^{-8}$, and the center-frequency Earth-term benchmark gives the conditional mode-optimized envelope $\rho_4<4.40\times10^{-16}$.  The fiducial primordial amplitude is therefore far below current PTA sensitivity, while the exact cubic response subspace remains a well-defined target for future likelihood analyses.  The symmetry-adapted basis and estimator turn the compact-topology prediction into a concrete template for PTA likelihood analyses.





\section*{Declaration of generative AI and AI-assisted technologies in the writing process}

During the preparation of this work, the authors used ChatGPT 5.5 (OpenAI) and Kimi K3 (Moonshot AI) for language polishing and for assistance with checking derivations and numerical calculations. After using these tools, the authors reviewed and edited the content as needed and take full responsibility for the content of the publication.

\begin{acknowledgments}
This work is supported by the National Key R\&D Program of China under Grants No. 2024YFC2206902 and No. 2025YFE0217300.
\end{acknowledgments}




\begin{thebibliography}{99}
\raggedright
\interlinepenalty=10000
\setlength{\itemsep}{3pt}

\bibitem{LachiezeRey1995}
M. Lachi\`eze-Rey and J.-P. Luminet,
Cosmic topology,
Phys. Rep. \textbf{254}, 135--214 (1995).
\mbox{\url{https://doi.org/10.1016/0370-1573(94)00085-H}}.

\bibitem{Levin2002}
J. Levin,
Topology and the cosmic microwave background,
Phys. Rep. \textbf{365}, 251--333 (2002),
arXiv:gr-qc/0108043.
\mbox{\url{https://doi.org/10.1016/S0370-1573(02)00018-2}}.

\bibitem{Cornish1998}
N. J. Cornish, D. N. Spergel, and G. D. Starkman,
Circles in the sky: Finding topology with the microwave background radiation,
Class. Quantum Grav. \textbf{15}, 2657--2670 (1998),
arXiv:astro-ph/9801212.
\mbox{\url{https://doi.org/10.1088/0264-9381/15/9/013}}.

\bibitem{Planck2015Topology}
P. A. R. Ade et al. (Planck Collaboration),
Planck 2015 results. XVIII. Background geometry and topology of the Universe,
Astron. Astrophys. \textbf{594}, A18 (2016),
arXiv:1502.01593 [astro-ph.CO].
\mbox{\url{https://doi.org/10.1051/0004-6361/201525829}}.

\bibitem{NANOGrav2023Evidence}
G. Agazie et al. (NANOGrav Collaboration),
The NANOGrav 15 yr Data Set: Evidence for a gravitational-wave background,
Astrophys. J. Lett. \textbf{951}, L8 (2023),
arXiv:2306.16213 [astro-ph.HE].
\mbox{\url{https://doi.org/10.3847/2041-8213/acdac6}}.

\bibitem{EPTA2023GWB}
J. Antoniadis et al. (EPTA Collaboration and InPTA Collaboration),
The second data release from the European Pulsar Timing Array. III. Search for gravitational wave signals,
Astron. Astrophys. \textbf{678}, A50 (2023),
arXiv:2306.16214 [astro-ph.HE].
\mbox{\url{https://doi.org/10.1051/0004-6361/202346844}}.

\bibitem{CPTA2023}
H. Xu et al. (CPTA Collaboration),
Searching for the Nano-Hertz stochastic gravitational wave background with the Chinese Pulsar Timing Array Data Release I,
Res. Astron. Astrophys. \textbf{23}, 075024 (2023),
arXiv:2306.16216 [astro-ph.HE].
\mbox{\url{https://doi.org/10.1088/1674-4527/acdfa5}}.

\bibitem{PPTA2023}
D. J. Reardon et al. (PPTA Collaboration),
Search for an isotropic gravitational-wave background with the Parkes Pulsar Timing Array,
Astrophys. J. Lett. \textbf{951}, L6 (2023),
arXiv:2306.16215 [astro-ph.HE].
\mbox{\url{https://doi.org/10.3847/2041-8213/acdd02}}.

\bibitem{LISA2017}
P. Amaro-Seoane et al. (LISA Collaboration),
Laser Interferometer Space Antenna,
arXiv:1702.00786 [astro-ph.IM] (2017).
\mbox{\url{https://doi.org/10.48550/arXiv.1702.00786}}.

\bibitem{Taiji2021}
Z. Luo, Y. Wang, Y. Wu, W. Hu, and G. Jin,
The Taiji program: A concise overview,
Prog. Theor. Exp. Phys. \textbf{2021}, 05A108 (2021).
\mbox{\url{https://doi.org/10.1093/ptep/ptaa083}}.

\bibitem{TianQin2016}
J. Luo et al. (TianQin Collaboration),
TianQin: A space-borne gravitational wave detector,
Class. Quantum Grav. \textbf{33}, 035010 (2016),
arXiv:1512.02076 [astro-ph.IM].
\mbox{\url{https://doi.org/10.1088/0264-9381/33/3/035010}}.

\bibitem{Reboucas2005}
M. J. Rebou\c{c}as,
A brief introduction to cosmic topology,
AIP Conf. Proc. \textbf{782}, 188--201 (2005),
arXiv:astro-ph/0504365.
\mbox{\url{https://doi.org/10.1063/1.2032731}}.

\bibitem{Gowdy1971}
R. H. Gowdy,
Gravitational waves in closed universes,
Phys. Rev. Lett. \textbf{27}, 826--829 (1971).
\mbox{\url{https://doi.org/10.1103/PhysRevLett.27.826}}.
Erratum, Phys. Rev. Lett. \textbf{27}, 1102 (1971). \mbox{\url{https://doi.org/10.1103/PhysRevLett.27.1102.4}}.

\bibitem{GriffithsPodolsky2009}
J. B. Griffiths and J. Podolsk\'y,
\textit{Exact Space-Times in Einstein's General Relativity}
(Cambridge University Press, Cambridge, 2009).
\mbox{\url{https://doi.org/10.1017/CBO9780511635397}}.

\bibitem{Shi2025}
C. Shi, X. Che, Z. Huang, Y.-M. Hu, and J. Mei,
Gravitational waves and cosmic boundary,
Phys. Rev. D \textbf{111}, 023022 (2025),
arXiv:2411.17177 [gr-qc].
\mbox{\url{https://doi.org/10.1103/PhysRevD.111.023022}}.

\bibitem{COMPACT2023}
P. Petersen et al. (COMPACT Collaboration),
Cosmic topology. Part I. Limits on orientable Euclidean manifolds from circle searches,
JCAP \textbf{01}, 030 (2023),
arXiv:2211.02603 [astro-ph.CO].
\mbox{\url{https://doi.org/10.1088/1475-7516/2023/01/030}}.
D. P. Mihaylov et al. (COMPACT Collaboration), Erratum, JCAP \textbf{04}, E01 (2024). \mbox{\url{https://doi.org/10.1088/1475-7516/2024/04/E01}}.

\bibitem{Mingarelli2013Anisotropy}
C. M. F. Mingarelli, T. Sidery, I. Mandel, and A. Vecchio,
Characterizing gravitational wave stochastic background anisotropy with pulsar timing arrays,
Phys. Rev. D \textbf{88}, 062005 (2013),
arXiv:1306.5394 [astro-ph.HE].
\mbox{\url{https://doi.org/10.1103/PhysRevD.88.062005}}.

\bibitem{TaylorGair2013}
S. R. Taylor and J. R. Gair,
Searching for anisotropic gravitational-wave backgrounds using pulsar timing arrays,
Phys. Rev. D \textbf{88}, 084001 (2013),
arXiv:1306.5395 [gr-qc].
\mbox{\url{https://doi.org/10.1103/PhysRevD.88.084001}}.

\bibitem{PolTaylorRomano2022}
N. Pol, S. R. Taylor, and J. D. Romano,
Forecasting pulsar timing array sensitivity to anisotropy in the stochastic gravitational wave background,
Astrophys. J. \textbf{940}, 173 (2022),
arXiv:2206.09936 [astro-ph.HE].
\mbox{\url{https://doi.org/10.3847/1538-4357/ac9836}}.

\bibitem{SureshAinMitra2021}
J. Suresh, A. Ain, and S. Mitra,
Unified mapmaking for an anisotropic stochastic gravitational wave background,
Phys. Rev. D \textbf{103}, 083024 (2021),
arXiv:2011.05969 [gr-qc].
\mbox{\url{https://doi.org/10.1103/PhysRevD.103.083024}}.

\bibitem{TaylorHaasterenSesana2020}
S. R. Taylor, R. van Haasteren, and A. Sesana,
From bright binaries to bumpy backgrounds: Mapping realistic gravitational wave skies with pulsar-timing arrays,
Phys. Rev. D \textbf{102}, 084039 (2020),
arXiv:2006.04810 [astro-ph.IM].
\mbox{\url{https://doi.org/10.1103/PhysRevD.102.084039}}.

\bibitem{JenkinsSakellariadou2018}
A. C. Jenkins and M. Sakellariadou,
Anisotropies in the stochastic gravitational-wave background: Formalism and the cosmic string case,
Phys. Rev. D \textbf{98}, 063509 (2018),
arXiv:1802.06046 [astro-ph.CO].
\mbox{\url{https://doi.org/10.1103/PhysRevD.98.063509}}.

\bibitem{Cui2023}
Y. Cui, S. Kumar, R. Sundrum, and Y. Tsai,
Unraveling cosmological anisotropies within stochastic gravitational wave backgrounds,
JCAP \textbf{10}, 064 (2023),
arXiv:2307.10360 [astro-ph.CO].
\mbox{\url{https://doi.org/10.1088/1475-7516/2023/10/064}}.

\bibitem{Malhotra2023}
A. Malhotra, E. Dimastrogiovanni, G. Dom\`enech, M. Fasiello, and G. Tasinato,
New universal property of cosmological gravitational wave anisotropies,
Phys. Rev. D \textbf{107}, 103502 (2023),
arXiv:2212.10316 [gr-qc].
\mbox{\url{https://doi.org/10.1103/PhysRevD.107.103502}}.

\bibitem{JiangSaitoZhang2026}
B. Jiang, R. Saito, and Y.-L. Zhang,
Universality of primordial anisotropies in gravitational wave background,
arXiv:2602.06562 [astro-ph.CO] (2026).
\mbox{\url{https://doi.org/10.48550/arXiv.2602.06562}}.

\bibitem{PritchardKamionkowski2005}
J. R. Pritchard and M. Kamionkowski,
Cosmic microwave background fluctuations from gravitational waves: An analytic approach,
Ann. Phys. \textbf{318}, 2--36 (2005),
arXiv:astro-ph/0412581.
\mbox{\url{https://doi.org/10.1016/j.aop.2005.03.005}}.

\bibitem{BoyleSteinhardt2008}
L. A. Boyle and P. J. Steinhardt,
Probing the early universe with inflationary gravitational waves,
Phys. Rev. D \textbf{77}, 063504 (2008),
arXiv:astro-ph/0512014.
\mbox{\url{https://doi.org/10.1103/PhysRevD.77.063504}}.

\bibitem{Hamermesh1962}
M. Hamermesh,
\textit{Group Theory and Its Application to Physical Problems}
(Addison-Wesley, Reading, MA, 1962);
Dover reprint, New York (1989), ISBN 978-0-486-66181-0.

\bibitem{Riazuelo2004}
A. Riazuelo, J.-P. Uzan, R. Lehoucq, and J. Weeks,
Simulating cosmic microwave background maps in multiconnected spaces,
Phys. Rev. D \textbf{69}, 103514 (2004),
arXiv:astro-ph/0212223.
\mbox{\url{https://doi.org/10.1103/PhysRevD.69.103514}}.

\bibitem{RubinOrdonez1984}
M. A. Rubin and C. R. Ord\'o\~nez,
Eigenvalues and degeneracies for $n$-dimensional tensor spherical harmonics,
J. Math. Phys. \textbf{25}, 2888--2894 (1984).
\mbox{\url{https://doi.org/10.1063/1.526034}}.

\bibitem{Tomita1982}
K. Tomita,
Tensor spherical and pseudo-spherical harmonics in four-dimensional spaces,
Prog. Theor. Phys. \textbf{68}, 310--313 (1982).
\mbox{\url{https://doi.org/10.1143/PTP.68.310}}.

\bibitem{Planck2018Parameters}
N. Aghanim et al. (Planck Collaboration),
Planck 2018 results. VI. Cosmological parameters,
Astron. Astrophys. \textbf{641}, A6 (2020),
arXiv:1807.06209 [astro-ph.CO].
\mbox{\url{https://doi.org/10.1051/0004-6361/201833910}}.

\bibitem{HellingsDowns1983}
R. W. Hellings and G. S. Downs,
Upper limits on the isotropic gravitational radiation background from pulsar timing analysis,
Astrophys. J. Lett. \textbf{265}, L39--L42 (1983).
\mbox{\url{https://doi.org/10.1086/183954}}.

\bibitem{RomanoCornish2017}
J. D. Romano and N. J. Cornish,
Detection methods for stochastic gravitational-wave backgrounds: A unified treatment,
Living Rev. Relativ. \textbf{20}, 2 (2017),
arXiv:1608.06889 [gr-qc].
\mbox{\url{https://doi.org/10.1007/s41114-017-0004-1}}.

\bibitem{NANOGrav2023Anisotropy}
G. Agazie et al. (NANOGrav Collaboration),
The NANOGrav 15 yr Data Set: Search for anisotropy in the gravitational-wave background,
Astrophys. J. Lett. \textbf{956}, L3 (2023),
arXiv:2306.16221 [astro-ph.HE].
\mbox{\url{https://doi.org/10.3847/2041-8213/acf4fd}}.

\bibitem{NANOGravTimingData}
{[dataset]} The NANOGrav Collaboration,
The NANOGrav 15-Year Data Set,
public timing release v1.0.1, Zenodo (2023).
\mbox{\url{https://doi.org/10.5281/zenodo.8104459}}.

\bibitem{NANOGravSensitivityData}
{[dataset]} The NANOGrav Collaboration,
Noise Spectra and Stochastic Background Sensitivity Curve for the NG15-year Dataset,
version 1.0.0, Zenodo (2023).
\mbox{\url{https://doi.org/10.5281/zenodo.8092346}}.

\bibitem{NG15Repository}
A. Johnson, P. Meyers, S. Taylor and S. Vigeland for the NANOGrav Collaboration,
Companion tutorials for the NANOGrav 15-year GWB analysis,
GitHub, commit \texttt{a3e8b87} (2025).
\mbox{\url{https://github.com/nanograv/15yr_stochastic_analysis}}
(accessed 18 December 2026).

\end{thebibliography}
\end{document}